\documentclass[pre,twocolumn]{revtex4-1}
\usepackage{bm}
\usepackage{amsmath}
\usepackage{graphicx}
\usepackage{xcolor}
\usepackage{booktabs}
\usepackage{mhchem}
\usepackage{float} 
\makeatletter
\usepackage{caption}
\usepackage[colorlinks,
urlcolor=black,
linkcolor=blue,
anchorcolor=blue,
citecolor=blue
]{hyperref}

\makeatother

\begin{document}

\title{Dynamic Self-Disorder and Magnetic Field Tunability of Heat Transport in the one-dimensional Compressible XY Model}

\author{Zhufei Xiao$^{1,2}$}
\author{Caixia Chen$^{1,2}$}

\author{Tao Huang$^{1,2}$} 
\email{taohonker@gmail.com}

\author{Chunhua Zeng$^{1,2}$}
\email{zchh2009@126.com}

\affiliation{ 
 $^{1}$Yunnan Key Laboratory of Complex Systems and Brain-Inspired Intelligence, Kunming University of Science and Technology, Kunming, 650500, Yunnan, China~\\
	$^{2}$Faculty of Science, Kunming University of Science and Technology, Kunming 650500, Yunnan, China~\\	
}
\begin{abstract}
	We investigate thermal conduction in a one-dimensional (1D) compressible XY (CXY) model characterized by a mutual coupling between particle orientation and position: lattice elasticity depends on spin configurations, and exchange integrals are sensitive to lattice displacements. We demonstrate that orientation-position coupling (OPC) acts as an intrinsic mechanism for integrability breaking, exhibiting a temperature-dependent dual role: at low temperatures, it suppresses ballistic transport via enhanced scattering, driving translational heat flow into an anomalous superdiffusive regime; at high temperatures, it sustains magnetic heat flow through a coupling-induced energy transduction effect. We identify distinct macroscopic transport behaviors across different temperature regimes: at low temperatures, the system exhibits a persistent preasymptotic finite-size crossover, whereas at high temperatures, it enters a stable scaling region with an effective exponent of $\gamma_{\text{eff}} \approx 1/2$. Furthermore, we find a nonmonotonic dependence of the heat flux on the external magnetic field, yielding an optimal field strength that maximizes thermal transport. This flux maximization, combined with the suppression of magnon energy transport in the strong-field regime—where energy is carried almost exclusively by lattice vibrations—provides a theoretical foundation for realizing tunable magnetoelastic thermal devices.

\end{abstract}
\maketitle

\section{\label{sec1}Introduction}

Heat conduction in one-dimensional (1D) chains has attracted significant attention due to the observation of anomalous heat transport phenomena, driving substantial theoretical and experimental advancements.~\citep{dhar2008heat, lepri2003thermal, chen2021non, li2012colloquium, gu2018colloquium,  benenti2023non, benenti2020anomalous, chang2008breakdown, aiyiti2018thermal, zhang2020size,el2021heat, wang2026two}. Investigations into 1D heat conduction have advanced our understanding of the microscopic conditions leading to the macroscopic Fourier's law in low-dimensional systems~\cite{prosen2000momentum, giardina2000finite, hu2000heat, li2003anomalous, prosen2005normal, dematteis2020coexistence, de2022anomalous}. Extensive studies on 1D lattices have established that heat transport properties are governed by the conservation laws and the integrability of the underlying Hamiltonian~\cite{prosen2000momentum, giardina2000finite, prosen2005normal}. Integrable models, such as the harmonic chain~\citep{rieder1967properties}, possess a large number of conserved quantities that prevent thermalization.Consequently, they typically exhibit ballistic transport, characterized by the absence of a bulk temperature gradient and a diverging thermal conductivity, which signifies a breakdown of macroscopic Fourier's law. In momentum-conserving nonintegrable nonintegrable systems, the breaking of integrability generally leads to anomalous heat conduction, wherein the thermal conductivity diverges in the thermodynamic limit. Prominent examples include the Fermi-Pasta-Ulam-Tsingou lattice~\citep{berman2005fermi, ford1992fermi, li2012thermal, li2005interface, wang2023controlling, li2010energy}, the diatomic Toda model~\cite{prosen2000momentum, hatano1999heat}, and the Heisenberg spin chain~\citep{li2019energy, savin2005thermal, bagchi2012thermally, bagchi2013spin}.  Conversely, models incorporating external on-site potentials break momentum conservation, thereby allowing the formation of bulk temperature gradients and exhibiting normal heat conduction behavior. Such models primarily include the Frenkel-Kontorova~\cite{li2005interface, hu2000heat, hu2005heat, ai2011heat, ai2010heat} and $\Phi^4$ models~\cite{zhao2006identifying, wang2019validity}, as well as the ``ding-a-ling" and "ding-dong" models with hard-core potentials~\cite{casati1984one}.

While the lattice vibrations and spin rotations used in past models were often discussed separately, in real materials, lattice vibrations and spin orientations coexist and interact. This coupling between particle orientation and position profoundly alters the statistical-mechanical and dynamical properties of the system. Investigations into analogous mechanisms, such as spin-lattice coupling~\cite{lee2010strong,ueda2023non}, magneto elastic interactions~\cite{paul2011magnetoelastic,bossini2021ultrafast}, spin-phonon coupling~\cite{rudolf2007spin}, and the compressible Ising model ~\cite{mitchell2006phase,tavazza2004phase}, have demonstrated that orientation-position coupling (OPC) can induce novel features in thermodynamic behaviors and phase transitions. For instance, the compressible Ising model exhibits phase separation when the exchange energy is modulated by elastic interactions~\cite{mitchell2006phase}, whereas elasticity in the two-dimensional XY model enhances the stability of spin orientation structures~\cite{xiao2024orientation}. Furthermore, OPC in the Doye model triggers first-order solid-solid transitions within the system~\cite{huang2020melting,huang2022internal}. 
In the context of heat conduction, OPC fundamentally alters the transport dynamics. Unlike static disorder or fixed anharmonic potentials~\cite{dhar2008heat}, this coupling creates a fluctuating energy landscape wherein phonon propagation is actively modulated by spin excitations. Consequently, the energy flux is governed by a complex interplay of phonon-phonon, spin-spin, and phonon-magnon scattering processes~\cite{savin2007thermal}. Crucially, this interaction acts as an intrinsic source of temperature-dependent dynamic self-disorder. Such robust internal modulation can significantly alter the scaling laws governing anomalous heat transport. Investigating this dynamic self-disorder is essential not only for deepening the theoretical understanding of integrability breaking and anomalous phenomena in low-dimensional heat conduction, but also for guiding the design of highly tunable solid-state caloritronic devices—such as magneto-thermal switches and variable thermal resistors—wherein heat flow is actively controlled by external fields.

To investigate the impact of OPC on the thermal transport properties of 1D chains, as well as modulation of this transport by external fields, we perform nonequilibrium molecular dynamics (NEMD) simulations on a 1D compressible XY (CXY) model. We systematically compare this system with the integrable harmonic chain and the classical XY spin chain. We demonstrate that OPC acts as an intrinsic integrability-breaking mechanism that alters the transport dynamics across various temperature regimes. Finite-size scaling analysis reveals that low-temperature transport is dominated by an extended preasymptotic finite-size crossover, whereas high-temperature transport enters a stable apparent scaling regime characterized by an effective exponent $\gamma_{\rm eff} \approx 1/2$. Furthermore, we uncover a nonmonotonic dependence of the total heat flux on an external magnetic field.

\section{\label{sec2}Model and Simulation Methods}
\begin{figure}[htbp]
	\begin{centering}
		\includegraphics[width=8.5cm]{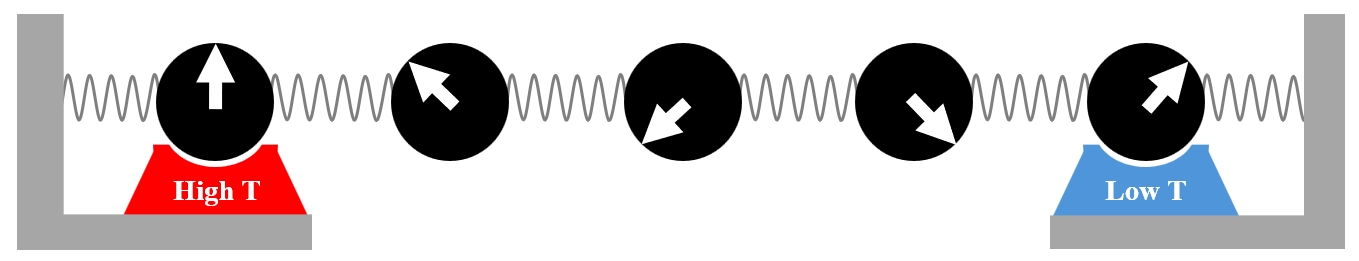}
		\par\end{centering}
	\caption{\label{Fig1}Schematic illustration of the model. The system consists of $N$ coupled particles, where each site $i$ possesses both translational ($x_i$) and rotational ($\theta_i$) DOFs. The chain is subjected to fixed boundary conditions, with the terminal particles coupled to Langevin heat baths at temperatures $T_{\rm L}$ and $T_{\rm R}$, respectively.}
\end{figure}
We investigate a 1D CXY model, which extends the harmonic chain by incorporating OPC, as illustrated in Fig.~\ref{Fig1}. The system consists of a chain of $N$ particles, where each site $i$ possesses both translational ($x_i$) and rotational ($\theta_i$) degrees of freedom (DOFs).  The Hamiltonian of the system, comprising translational and rotational kinetic energies, the nearest-neighbor interaction, and the Zeeman energy, is given by
\begin{equation}
	\begin{aligned}
		H=\sum_{i=1}^{N}[\frac{1}{2}mv_{i}^{2}+\frac{1}{2}I\omega_{i}^{2}]+\sum_{i=0}^{N}\Phi_{i,i+1}+\sum_{i=1}^{N}\textbf{B}_{i}.
	\end{aligned}\label{eq1} 
\end{equation} 
Here, $v_{i}=\dot x_{i}$ is the particle's velocity and $\omega_{i} = \dot\theta_{i}$ is the particle's angular velocity. For simplicity, we set the mass $m$ and moment of inertia $I$ to unity ($m=I=1.0$). The indices $i=0$ and $i=N+1$ represent the left and right boundaries, respectively, i.e., $x_{0}=x_{N+1}=\theta_{0}=\theta_{N+1}=0$ and $v_{0}=v_{N+1}=\omega_{0}=\omega_{N+1}=0$. The external magnetic field term is defined as $\mathbf{B}_i = -B \cos \theta_i$, tending to align spins horizontally. The core feature of the model lies in the nearest-neighbor interaction potential $\Phi$, which couples lattice strain to relative spin orientation
\begin{equation}
	\begin{aligned}
	\Phi(\Delta x, \Delta \theta)=[\alpha + \frac{1}{2}(\Delta x)^2]\times[\beta -\cos(\Delta \theta)],
	\end{aligned}\label{eq2}
\end{equation}
where $\Delta x = x_{i+1}-x_{i}$, $\Delta \theta = \theta_{i+1}-\theta_{i}$. The position-dependent factor $\alpha + \frac{1}{2}(\Delta x)^2$ and the orientation-dependent factor $\beta  -\cos(\Delta \theta)$ take the form of the Harmonic model and classical XY model, respectively. To ensure the system possesses a stable ground state and behaves physically as a solid (preventing lattice collapse), we set $\alpha=1.0$ and $\beta=2.0$.

To study non-equilibrium thermal transport, the particles at the boundaries are coupled to Langevin heat baths. The equations of motion are governed by:

\begin{equation}
	\begin{aligned} 
		 m\dot{v}_{i} &= -\frac{\partial H}{\partial x_i} - \mu_{i \in \text{bath}} (\lambda_{t} v_{i} - \xi_i(t)),
	\end{aligned}\label{eq3}
\end{equation}
\begin{equation}
	\begin{aligned} 
		I\dot{\omega}_{i} &= -\frac{\partial H}{\partial \theta_i} - \mu_{i \in \text{bath}} (\lambda_{r}\omega_{i} - \eta_i(t)),
	\end{aligned}\label{eq4}
\end{equation}
where $\mu_{i \in \text{bath}}$ is $1$ for the boundary particle and $0$ otherwise. The friction coefficient is set to $\lambda_{\rm t} = \lambda_{\rm r} = 1.0$.  The terms $\xi_i(t)$ and $\eta_i(t)$ are Gaussian white noise applied to the particles, satisfying

\begin{equation}
	\begin{aligned} 
		& \langle\xi_{i}(t)\rangle=0, \langle\eta_{i}(t)\rangle=0,
	\end{aligned}\label{eq5}
\end{equation}
\begin{equation}
	\begin{aligned} 
		& \langle {\xi}_{i}(t){\xi}_{i}(t')\rangle=2{\lambda}_{\rm t} k_{\mathrm{B}}T_{i}\delta(t-t'),
	\end{aligned}\label{eq6}
\end{equation}
\begin{equation}
	\begin{aligned} 
		& \langle\eta_{i}(t)\eta_{i}(t')\rangle=2\lambda_{\rm r}k_{\mathrm{B}}T_{i}\delta(t-t'),
	\end{aligned}\label{eq7}
\end{equation}
where $\langle\cdots\rangle$ represents the ensemble average. 

Unless otherwise specified, the system size is fixed at $N = 1022$, with the $1$st and $N$th particles linked to Langevin thermostats. The equations of motion were integrated using a second-order BAOAB algorithm~\cite{milstein2004stochastic} implemented implemented via custom CUDA-based code for GPU acceleration, with a time step of $\Delta t=0.005$. The left and right reservoirs are maintained at temperatures $T_L = \bar{T} (1 + \Delta T)$ and $T_R = \bar{T} (1 - \Delta T)$ , respectively, where $\Delta T = 0.1$ sets the relative temperature difference. Simulations were conducted across a range of average temperatures $\bar{T}$ and magnetic field strengths $B$. All statistical observables were computed after the system reached a nonequilibrium steady state (NESS).

\section{\label{sec3}Results}
To characterize the thermal transport properties of the CXY model in the NESS, it is necessary to define the local temperature, local heat flux, and thermal conductivity of the system.

The local temperature at the $i$th particle in the system is defined as~\cite{li2005interface}
  
\begin{equation}
	\begin{aligned} 
		T^{\rm t}_{i} = \langle v_{i}^{2}\rangle, 
	\end{aligned}\label{eq8}
\end{equation}
\begin{equation}
	\begin{aligned} 
		T^{\rm r}_{i} = \langle \omega_{i}^{2}\rangle, 
	\end{aligned}\label{eq9}
\end{equation}
where $T^{\rm t}_{i}$ and $T^{\rm r}_{i}$ represent the translational and rotational temperatures of the $i$-th particle, respectively, and $\langle \dots \rangle$ denotes time averaging. The local temperatures for the harmonic chain and the classical XY spin chain are defined analogously as $T^{\rm Harm}_{i}=\langle (v^{\rm Harm}_{i})^{2}\rangle$ and $T^{\rm XY}_{i}=\langle (\omega^{\rm XY}_{i})^{2}\rangle$.

To define the local heat flux and address the continuous energy transfer between the translational and rotational sectors, we derive the expression for the heat current from the discrete continuity equation. Following the symmetric energy partition principle, the local energy $e_i$ at site $i$ comprises the kinetic energies, half of the bond energy shared with its nearest neighbors, alongside the on-site Zeeman energy:
\begin{equation}
\begin{aligned}
e_i = \frac{1}{2}mv_i^2 + \frac{1}{2}I\omega_i^2 + \frac{1}{2}(\Phi_{i-1,i} + \Phi_{i,i+1}) - B\cos\theta_i.
\end{aligned}\label{eq10}
\end{equation}
Defining the bond forces as $f_{i,i+1} = -\frac{\partial \Phi_{i,i+1}}{\partial x_i}$ and torques as $\tau_{i,i+1} = -\frac{\partial \Phi_{i,i+1}}{\partial \theta_i}$, we compute the time derivative of $e_i$. Substituting the equations of motion ($\dot{v}_i = f_{i,i+1} - f_{i-1,i}$ and $\dot{\omega}_i = \tau_{i,i+1} - \tau_{i-1,i} - B\sin\theta_i$), the work done by the external magnetic field ($\pm B\omega_i\sin\theta_i$) cancels out. Expanding the time derivatives of the bond energy via the chain rule, $\dot{\Phi}_{i,i+1} = f_{i,i+1}(v_{i+1} - v_i) + \tau_{i,i+1}(\omega_{i+1} - \omega_i)$, and rearranging the remaining terms into the discrete continuity equation $\dot{e}_i = J_{i-1}^{\rm theo} - J_i^{\rm theo}$, we obtain the theoretical bond-centered heat fluxes. The total theoretical flux $J_i^{\rm theo} = J_i^{\rm t, \rm theo} + J_i^{\rm r, \rm theo}$ is thus composed of:
\begin{equation}
\begin{aligned}
J_i^{\rm t, theo} &= -\frac{1}{2}f_{i,i+1}(v_i + v_{i+1}), \\
J_i^{\rm r, theo} &= -\frac{1}{2}\tau_{i,i+1}(\omega_i + \omega_{i+1}).
\end{aligned}\label{eq11}
\end{equation}

In the NESS, the system dynamics are constrained by two rigorous stationarity conditions. First, the time-averaged total derivative of the bond energy must vanish ($\langle \dot{\Phi}_{i,i+1} \rangle = 0$). By taking the time average of its expansion, we define the local energy transfer rate from the rotational to the translational sector:
\begin{equation}
\begin{aligned}
\langle f_{i,i+1}(v_{i+1} - v_i) \rangle = -\langle \tau_{i,i+1}(\omega_{i+1} - \omega_i) \rangle \equiv \langle Q_{i,i+1}^{\rm r \to t} \rangle.
\end{aligned}\label{eq12}
\end{equation}
Second, the stationarity of the local translational kinetic energy ($\langle \dot{K}_i^{\rm t} \rangle = \langle v_i \dot{v}_i \rangle = 0$) yields the microscopic identity $\langle f_{i-1,i} v_i \rangle = \langle f_{i,i+1} v_i \rangle$. We apply this identity to evaluate the divergence of the theoretical translational heat flux $\langle J_{i-1}^{\rm t, theo} - J_i^{\rm t, theo} \rangle$. The cross terms involving $v_i$ are eliminated, simplifying the divergence to an intermediate state $-\frac{1}{2}\langle f_{i-1,i}v_{i-1} \rangle + \frac{1}{2}\langle f_{i,i+1}v_{i+1} \rangle$. Expanding the remaining terms using the transfer rate $Q$ from Eq.~(\ref{eq12}) (e.g., $\langle f_{i,i+1}v_{i+1} \rangle = \langle f_{i,i+1}v_i \rangle + \langle Q_{i,i+1}^{\rm r \to t} \rangle$) and applying the kinetic stationarity condition once more cancels the resultant local terms. Defining the average local energy transfer rate as $q_i \equiv \frac{1}{2}( \langle Q_{i-1,i}^{\rm r \to t} \rangle + \langle Q_{i,i+1}^{\rm r \to t} \rangle )$, we analytically determine the local divergence:
\begin{equation}
\begin{aligned}
\langle J_{i-1}^{\rm t, theo} - J_i^{\rm t, theo} \rangle = q_i \neq 0.
\end{aligned}\label{eq13}
\end{equation}
This nonzero divergence analytically demonstrates that the OPC induces continuous energy exchange between the two DOFs, rendering the individual heat currents spatially nonconserved.

\begin{figure}[htbp]
\begin{flushleft}
\includegraphics[width=8.5cm]{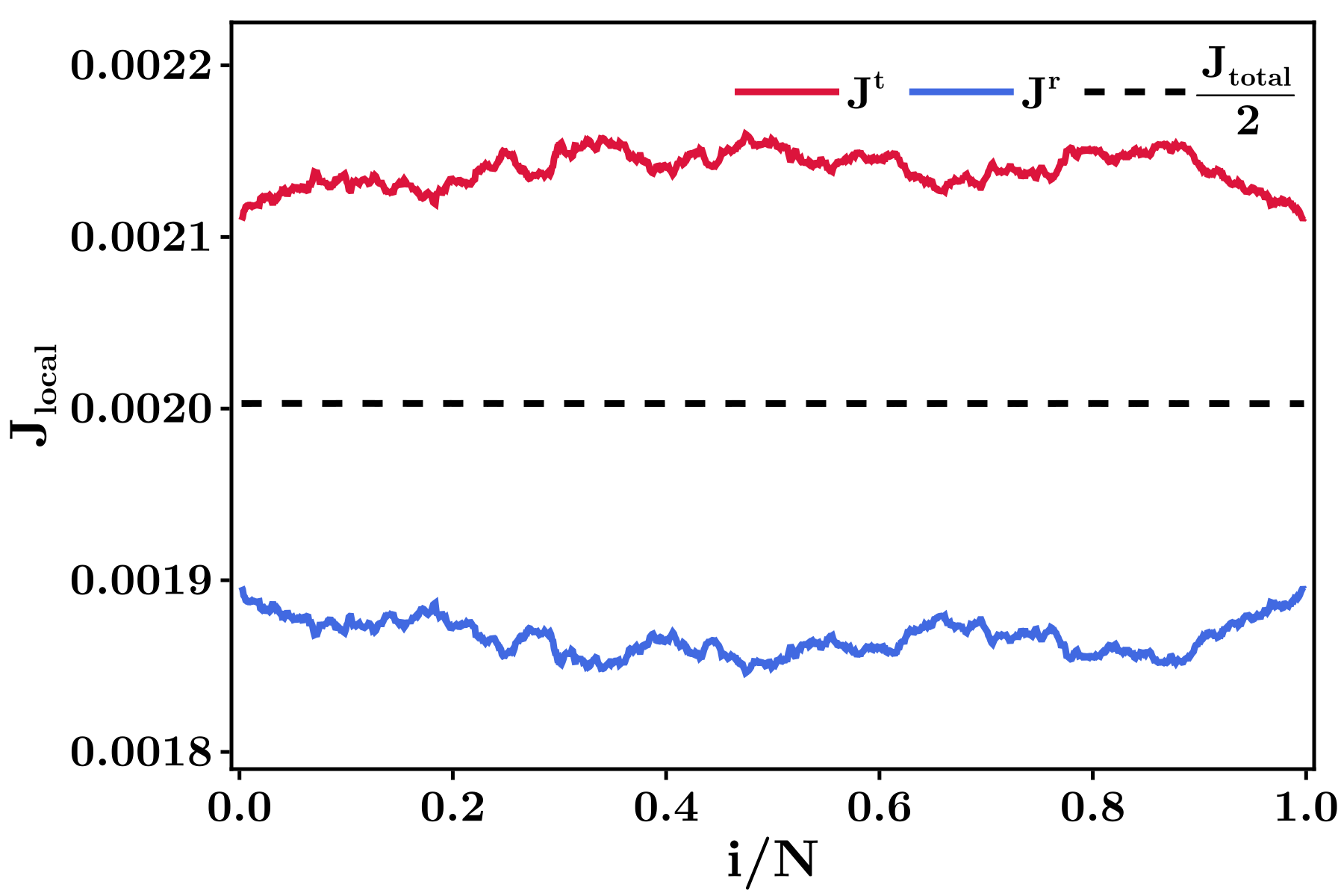}
\par\end{flushleft}
\caption{\label{Fig2} Spatial profiles of the local heat flux components in the NESS. The translational heat flux $J^{\rm t}$ (solid red line) and the rotational heat flux $J^{\rm r}$ (solid blue line) exhibit complementary spatial variations. In contrast, the total heat flux, represented here by $J_{\rm total}/2$ (dashed black line), is conserved along the chain.}
\end{figure}

To establish a computationally efficient form corresponding to our numerical implementation, we revisit the total theoretical heat current. Its spatial average can be grouped as $\langle J_i^{\rm theo} \rangle = -\frac{1}{2} [ (\langle f_{i,i+1}v_i + \tau_{i,i+1}\omega_i \rangle) + (\langle f_{i,i+1}v_{i+1} + \tau_{i,i+1}\omega_{i+1} \rangle) ]$. Returning to the zero-net-work condition on bonds ($\langle \dot{\Phi}_{i,i+1} \rangle = 0$), the total energy flux entering a bond equals the flux leaving it: $\langle f_{i,i+1}v_{i+1} + \tau_{i,i+1}\omega_{i+1} \rangle = \langle f_{i,i+1}v_i + \tau_{i,i+1}\omega_i \rangle$. Substituting this identity eliminates the symmetry factor ($1/2$). Dropping the negative sign convention such that the flux is defined as the forward mechanical power exerted by site $i$ on site $i+1$, the effective local transport in the NESS reduces into a site-centered form:
\begin{equation}
\begin{aligned}
J = \langle f_{i,i+1} v_i \rangle + \langle \tau_{i,i+1} \omega_i \rangle = J_{i}^{\rm t} + J_{i}^{\rm r} ,
\end{aligned}\label{eq14}
\end{equation}
where $J_i^{\rm t} = \langle f_{i,i+1} v_i \rangle$ and $J_i^{\rm r} = \langle \tau_{i,i+1} \omega_i \rangle$ measure the discrete energy flux components. While the total flux $J$ is conserved ($\langle J_{i-1} - J_i \rangle \equiv 0$), the numerical components $J_i^{\rm t}$ and $J_i^{\rm r}$ differ from their symmetric theoretical counterparts by $\pm \frac{1}{2} \langle Q_{i,i+1}^{\rm r \to t} \rangle$, reflecting the intra-bond energy conversion. This complementary spatial variation of the components, alongside the rigorous conservation of the total heat current, is validated by our numerical results (see Fig.~\ref{Fig2}). Similarly, the local heat fluxes for the harmonic and classical XY chains are computed as $J_i^{\rm Harm} = \langle f_{i, i+1}^{\rm Harm} v_i^{\rm Harm} \rangle$ and $J_i^{\rm XY} = \langle \tau_{i, i+1}^{\rm XY} \omega_i^{\rm XY} \rangle$.

The thermal conductivity $\kappa$ is computed via Fourier's law:
\begin{equation}
	\begin{aligned}     
		 \kappa= -\frac{J}{\nabla T} ,
	\end{aligned}\label{eq15}
\end{equation}
where $\kappa$, $J$ and $\nabla T$ are thermal conductivity, heat flux and temperature gradient, respectively.To exclude the effects of boundary thermal resistance, the temperature gradient $\nabla T$ is extracted by linearly fitting the local temperature profile over the bulk region of the system ($i/N \in [0.2, 0.8]$).

\subsection{\label{subsec1}Dynamic Self-Disorder and Finite-Size Scaling Analysis}

\begin{figure}[htbp]
	\begin{flushleft}
		\includegraphics[width=8.5cm]{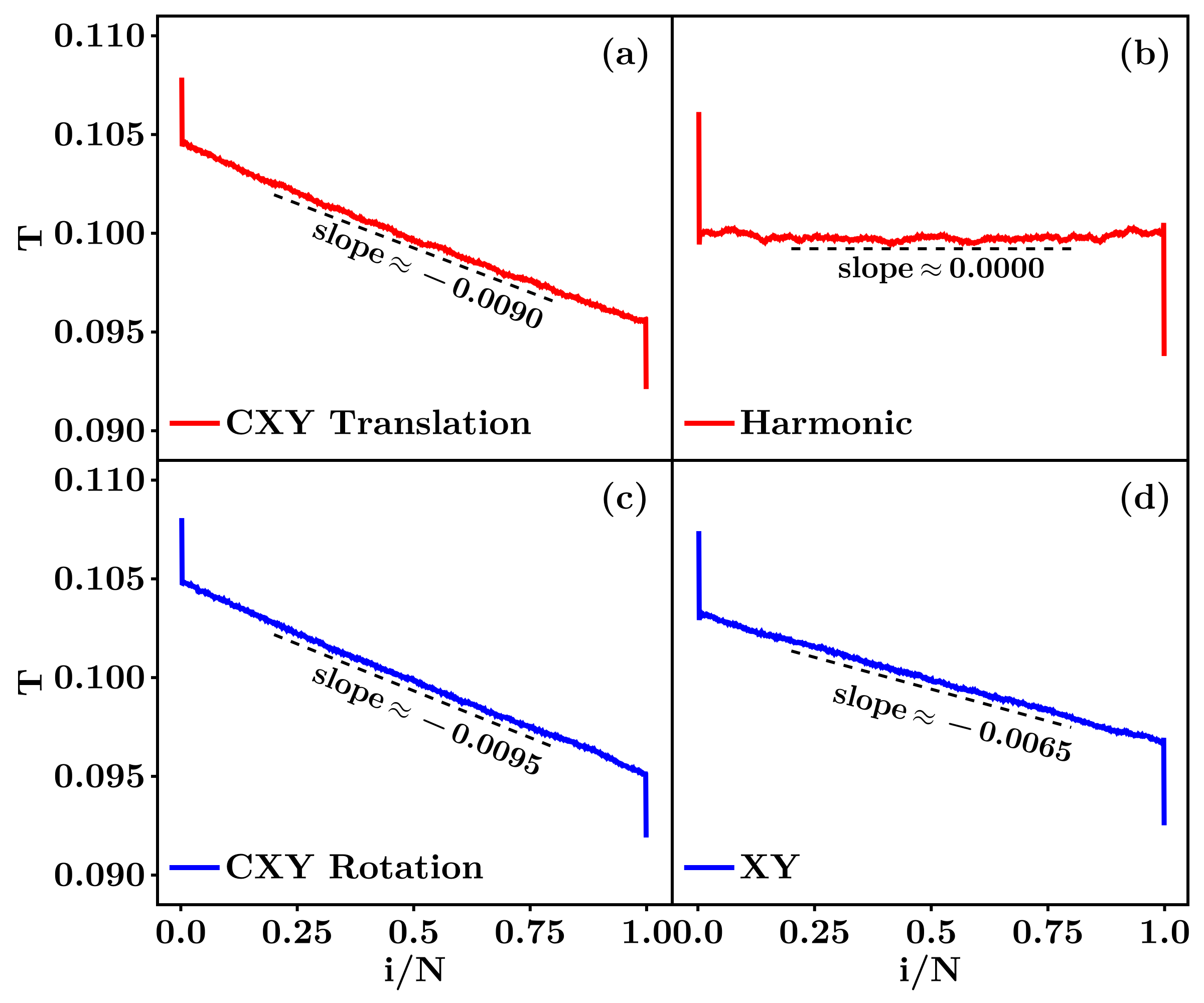}
		\par\end{flushleft}
	\caption{\label{Fig3}Steady-state spatial temperature profiles at an average temperature $\bar{T}=0.1$. (a) Translational temperature $T^{\rm t}$ and (c) rotational temperature $T^{\rm r}$ for the CXY model. For comparison, the profiles for (b) the pure harmonic chain and (d) the classical XY spin chain are shown.}
\end{figure}

The contrast in thermal transport regimes is immediately evident from the steady-state temperature profiles. As shown in Fig.~\ref{Fig3}(b), the pure harmonic chain maintains a vanishing temperature gradient ($T_{i} \approx \text{const}$) in the bulk, a hallmark of ballistic transport in integrable systems where the phonon mean free path exceeds the system size ($\ell \gg N$).  In such integrable systems, energy carriers propagate without scattering, leading to infinite thermal conductivity in the thermodynamic limit. Conversely, the translational DOF in the CXY chain exhibit a pronounced temperature gradient (Fig.~\ref{Fig3}(a)), indicating that the OPC induces a ``dynamic self-disorder"—temporal and spatial fluctuations in lattice stiffness driven by spin rotations—which effectively scatters phonons. Similarly, the rotational DOF  in the CXY chain (Fig.~\ref{Fig3}(c)) display a steeper gradient compared to the pure XY chain (Fig.~\ref{Fig3}(d)), suggesting that lattice vibrations act as an additional scattering channel for spin waves, thereby enhancing the thermal resistance of the magnetic subsystem.

\begin{figure}[htbp]
	\begin{flushleft}
		\includegraphics[width=8.0cm]{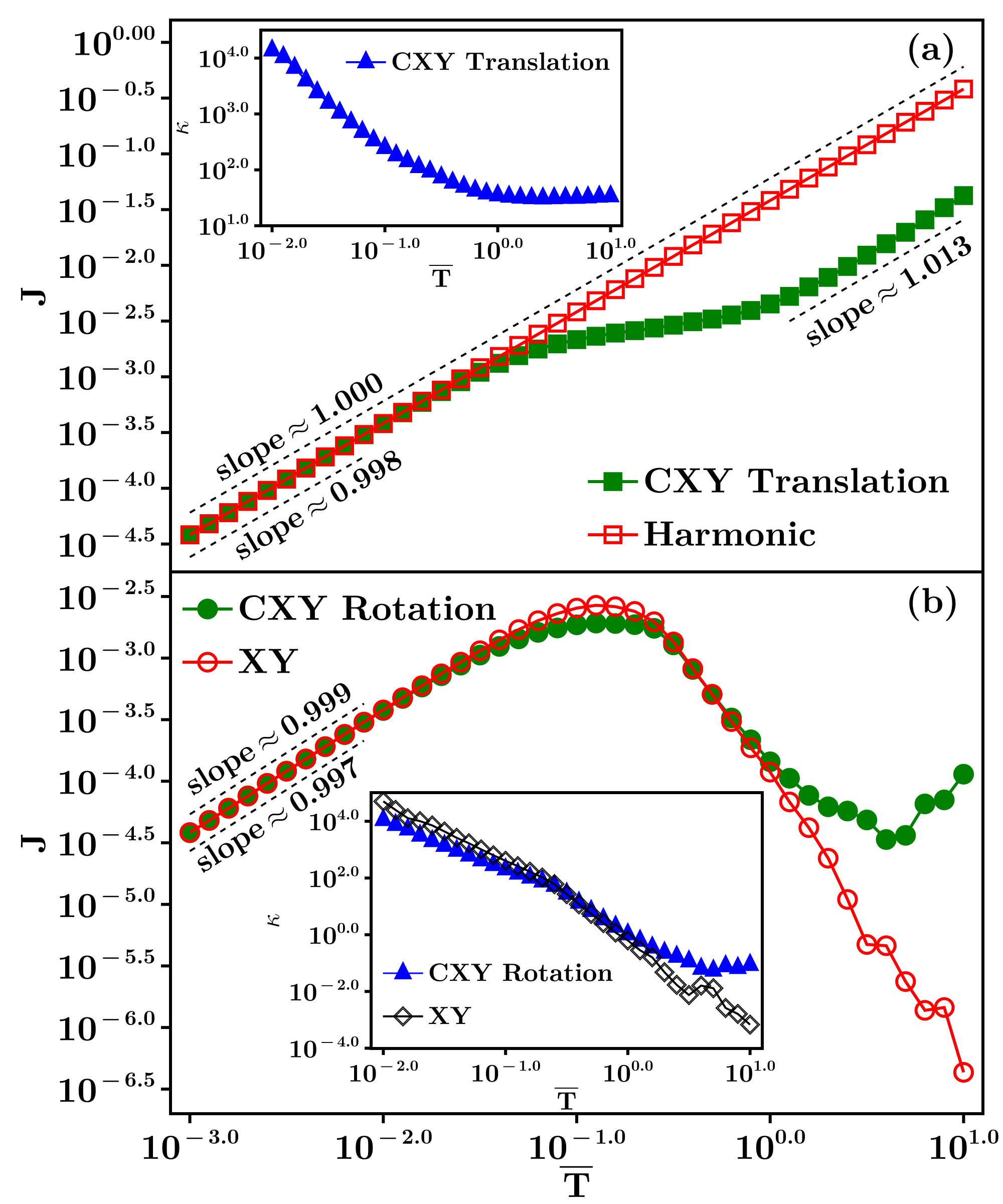}
		\par\end{flushleft}
	\caption{\label{Fig4} Temperature dependence of the steady-state heat flux $J$. (a) Translational heat flux $J_{\rm t}$ for the CXY model (green squares) compared to the harmonic chain (red squares). (b) Rotational heat flux $J^{\rm r}$ for the CXY model (green circles) compared to the pure XY chain (red circles). The insets display the corresponding thermal conductivity $\kappa$ as a function of average temperature $\bar{T}$.}
\end{figure}

Fig.~\ref{Fig4} shows the dependence of heat flux $J$ and thermal conductivity $\kappa$ on the average temperature of the system $\bar{T}$. At low temperatures, the system behaves nearly harmonically. The spin angles are confined to small oscillations ($\cos(\Delta \theta) \approx 1 - \frac{1}{2}(\Delta \theta)^2$). The equations of motion linearize, and the coupling term becomes higher-order. Consequently, the heat flux $J$ scales linearly with $\bar{T}$ (slope $\approx 1.0$ in log-log plot), similar to the Harmonic and XY chains. The translational DOF and rotational DOF are effectively decoupled. As temperature rises, non-linear terms in the expansion of $\cos(\Delta \theta)$ become relevant. The ``dynamic self-disorder" mechanism is becoming increasingly evident. The heat flux $J^{\rm t}$ deviates downwards from the harmonic prediction (Fig.~\ref{Fig4}(a)), and thermal conductivity $\kappa$ becomes finite. This region represents the crossover from ballistic to anomalous super-diffusive transport.

\begin{figure}[htbp]
	\begin{centering}
		\includegraphics[width=8.5cm]{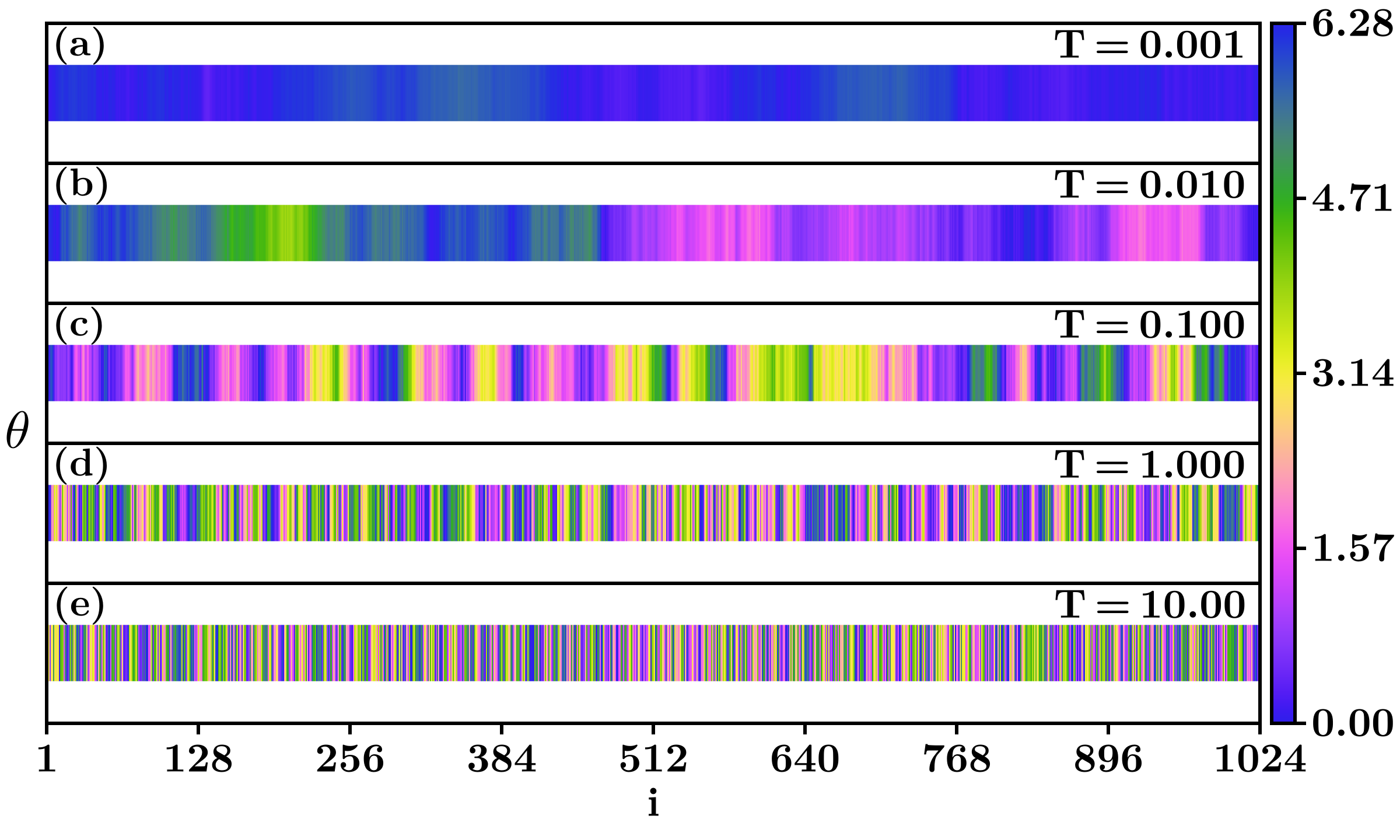}
		\par\end{centering}
	\caption{\label{Fig5}Snapshots of spin orientation $\theta_i$ along the chain at increasing temperatures. Panels (a)-(e) correspond to temperatures $T = 0.001, 0.01, 0.1, 1.0,$ and $10.0$, respectively. The color scale maps the angle $\theta \in [0, 2\pi)$.}
\end{figure}

At high temperatures, the spins gain enough thermal energy to overcome the potential barrier and undergo approximately free rotation. Consequently, the spin angles start to be randomly and uniformly distributed within $[0, 2\pi)$ (see the snapshots in Fig.~\ref{Fig5}). This corresponds to a ``melting" of the spin sublattice, transitioning from a solid-like ordered phase to a fluid-like disordered phase~\cite{wan2023effect}. In a standard XY model, this disorder destroys spin wave transport, causing $J^{\rm XY}$ and $\kappa^{\rm XY}$ to drop precipitously. However, in the CXY model, intense high-temperature lattice vibrations continuously transfer energy to the spin subsystem via the coupling term $\frac{1}{4}(\Delta x)^2(\Delta\theta)^{2} + O(\Delta^4)$, acting as an energy transduction mechanism. This results in an anomalous increase of heat flux in the rotational DOF ($J^{\rm r}$) at high temperatures, contrasting with the decay seen in the pure XY model.

\begin{figure}[htbp]
	\begin{centering}
		\includegraphics[width=8.5cm]{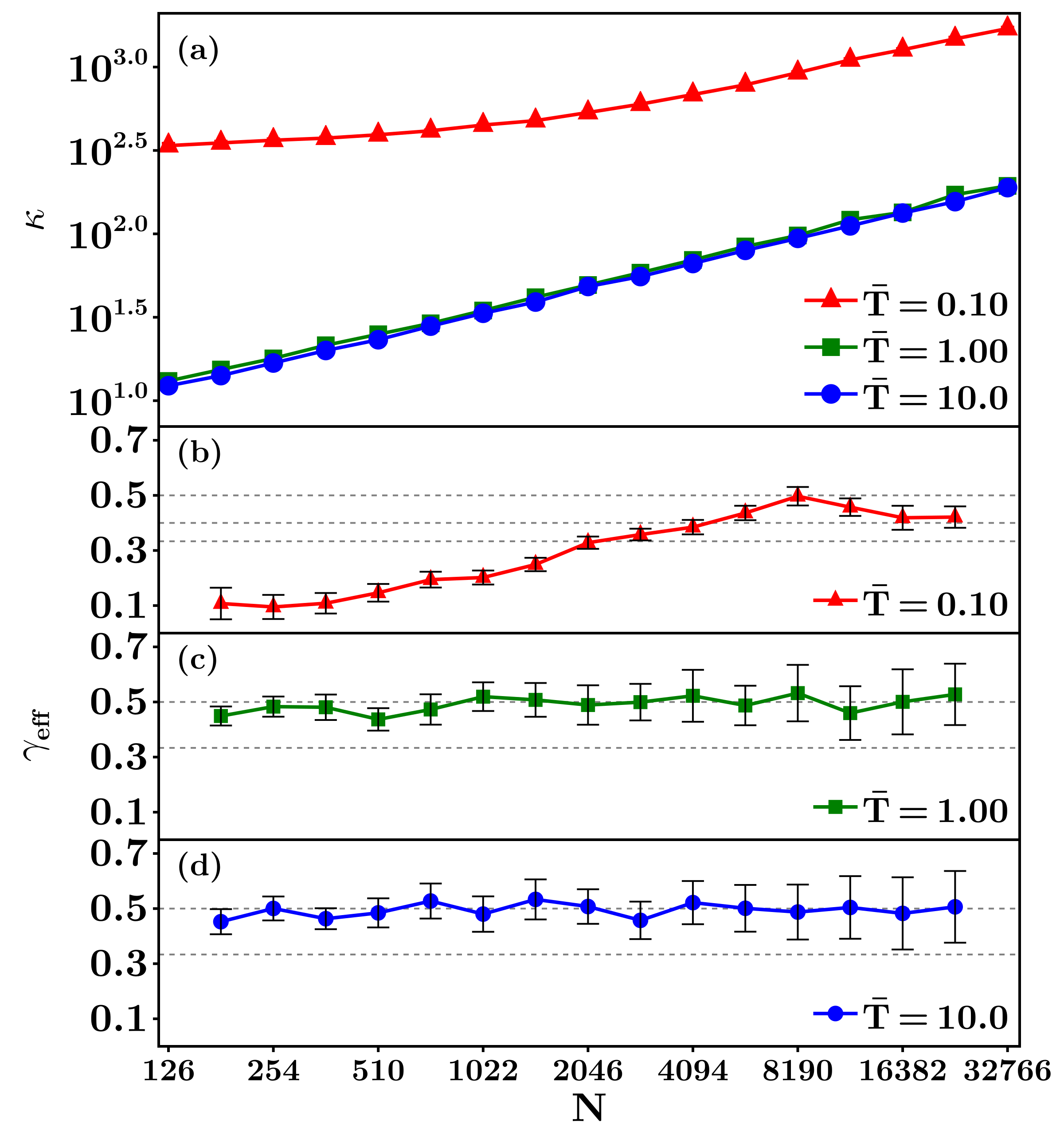}
		\par\end{centering}
	\caption{\label{Fig6}Finite-size scaling analysis of the thermal conductivity in the CXY model. (a) Total thermal conductivity $\kappa$ as a function of system size $N$ (ranging from $N=126$ to $32766$) on a log-log scale for average temperatures $\bar{T} = 0.1, 1.0$, and $10.0$. (b)-(d) The local effective scaling exponent $\gamma_{\text{eff}}$ evaluated over varying system sizes with $95\%$ confidence intervals for $\bar{T} = 0.1, 1.0$, and $10.0$, respectively. The x-axes in (b)-(d) are on a logarithmic scale. The dashed gray lines indicate theoretical reference values (e.g., $1/3$ and $1/2$).}
\end{figure}

Although the emergence of a finite temperature gradient (Fig.~\ref{Fig3}) and the deviation of the heat flux from harmonic scaling behavior (Fig.~\ref{Fig4})  indicate altered transport characteristics, we must examine the system-size dependence of the thermal conductivity $\kappa$ to uncover the nature of this anomalous transport. Therefore, we performed a finite-size scaling (FSS) analysis of the thermal conductivity. To ensure that the extracted exponents reflect the linear-response properties of the system, we applied a small temperature bias of $\Delta T = 0.1$~\citep{ruan2025subdiffusive, he2025unraveling,sun2024heat,bagchi2017thermal,yang2007thermal}. As illustrated in Fig.~\ref{Fig6}(a), $\kappa$ exhibits a divergence with system size ($\kappa \sim N^{\gamma}$). To assess whether the system has reached the asymptotic scaling limit and to assess the possible influence of finite-size effects, we calculated the local effective exponent $\gamma_{\rm eff}(N) = \Delta \ln \kappa / \Delta \ln N$ using the central difference method, and these exponents are shown in Figs.~\ref{Fig6}(b)--\ref{Fig6}(d). In this analysis, the statistical uncertainties correspond to a $95\%$ confidence interval.

In the low-temperature regime ($\bar{T} = 0.1$), the local effective exponent $\gamma_{\text{eff}}$ exhibits a nonmonotonic size dependence, climbing to a peak before retracting to $\approx 0.42$ [Fig. 6(b)]. This behavior reflects a prolonged preasymptotic finite-size crossover. The initial ascent arises as the system size exceeds the intrinsic mean free paths of mid-to-high-frequency phonons. These modes, which dominate the density of states, sequentially thermalize and thereby drive an accelerated growth in thermal conductivity. At larger scales, however, their thermal contributions saturate into a substantial size-independent background. Subsequent conductivity growth almost exclusively relies on ultralong-wavelength modes. Since these modes have small statistical weights, their marginal contributions are insufficient to maintain a high logarithmic derivative with respect to the cumulative background, which leads to a contraction of $\gamma_{\text{eff}}$. Thus, within the computationally accessible length scale, the interplay between long-wavelength modes and finite-size constraints persists, causing the system to remain in pre-asymptotic drift for extended periods.

Conversely, at higher temperatures ($\bar{T} = 1.0$ and $10.0$), the scaling behavior undergoes a transition. The effective exponent remains $\gamma_{\text{eff}}\approx 1/2$ across nearly all simulated system sizes (see  Figs.~\ref{Fig6}(c)–(d)). Microscopically, this transition corresponds to the ``melting" of the spin subsystem (as illustrated in Fig.~\ref{Fig5}). During this process, the uniform randomization of the spin angle $\theta$ acts as a temporally fluctuating dynamic disorder superimposed on the underlying lattice. This dynamic self-disorder serves as a momentum-conserving intrinsic scattering mechanism. It shortens the phonon mean free path, causing the system to rapidly enter  the apparent scaling regime at smaller system sizes. Notably, the $\kappa(N)$ curves for $\bar{T} = 1.0$ and $\bar{T} = 10.0$ nearly overlap in Fig.~\ref{Fig6}(a). This macroscopic degeneracy reflects a fundamental statistical property of the rotational DOF: once the temperature is sufficiently high to induce uniformly distributed random rotations, the probability density function of $\Delta\theta$ in phase space becomes uniform. Consequently, the statistical variance of the dynamic modulation term, $\beta - \cos(\Delta\theta)$, reaches its saturation value. Any further increase in temperature can no longer inject additional structural disorder into the subsystem. This saturated state ultimately gives rise to a temperature-insensitive effective transport scaling law.

\subsection{\label{subsec2}Microscopic Mechanism: Spectral Analysis}

\begin{figure}[htbp]
	\begin{flushleft}
		\includegraphics[width=8.5cm]{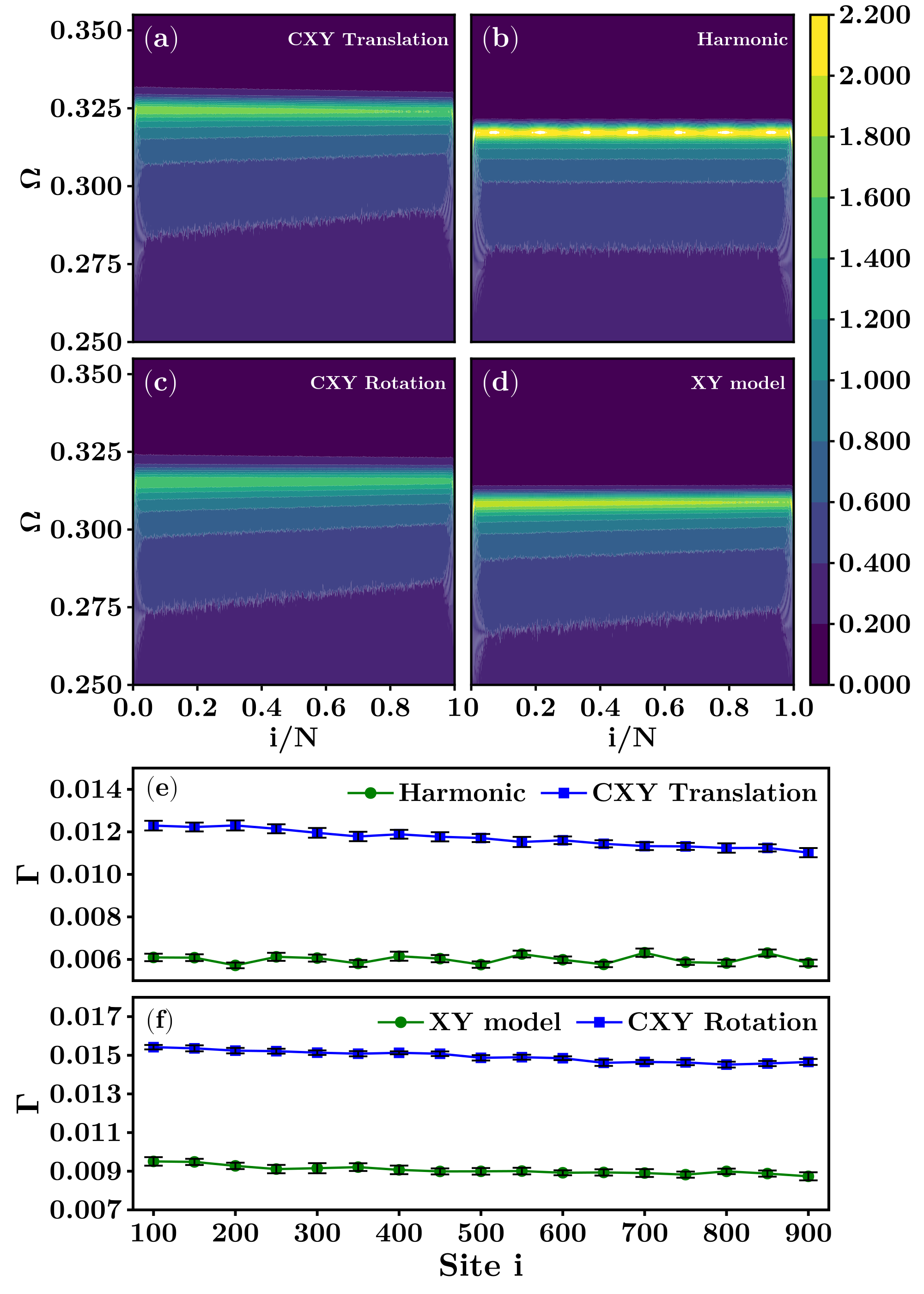}
	\par\end{flushleft}
	\caption{\label{Fig7} Power spectral density (PSD) analysis at $\bar{T}=0.1$. (a) and (b) Translational PSD for the CXY model and the pure harmonic chain. (c)-(d) Rotational PSD for the CXY model and the classical XY chain. (e)-(f) Local spectral linewidth at $\bar{T}=0.1$. Each data point at site $i$ represents a spatial average over a local segment of 50 consecutive lattice sites (from site $i$ to $i+49$). (e) Translational comparison: $\Gamma^{\rm t}$ vs $\Gamma^{\rm Harm}$. (f) Rotational comparison: $\Gamma^{\rm r}$ vs $\Gamma^{\rm XY}$.}
\end{figure}

To elucidate the microscopic origins of these transport phenomena, we evaluate the power spectral density (PSD) of the velocity autocorrelation functions at $\bar{T}=0.1$. Following the Wiener--Khinchin theorem~\cite{chatfield2019analysis}, the local PSD for a stationary random process is obtained via the Fourier transform of the local velocity autocorrelation function $\langle v_{i}\left(t\right)v_{i}\left(t+\tau \right)\rangle$ , expressed as
\begin{equation}
	\begin{aligned}     
		 \mathrm{PSD}_{i}(\Omega) = \int_{-\infty}^{+\infty}\langle v_{i}(t) v_{i}(t+\tau)\rangle e^{-\mathrm{i}\Omega\tau}d\tau ,
	\end{aligned}\label{eq16}
\end{equation}
where $\Omega$ is the angular frequency, $v_{i}(t)$ is the particle velocity at time $t$, and $\tau$ denotes the time lag. Similarly, the local cross-correlation spectrum between translational and rotational modes at site $i$ are explicitly evaluated using the local cross-correlation function, defined as $S_{v\omega ,i}\left(\Omega \right)=\int_{-\infty }^{+\infty } \left\langle v_{i}\left(t\right){\omega }_{i}\left(t+\tau \right)\right\rangle e^{-\mathrm{i}\Omega \tau }d\tau$.
Compared to the reference systems—the pure harmonic chain [Fig.~\ref{Fig7}(b)] and the classical XY spin chain [Fig.~\ref{Fig7}(d)]—the CXY model exhibits modifications in the spectral features for both the translational [Fig.~\ref{Fig7}(a)] and rotational [Fig.~\ref{Fig7}(c)] DOFs. Key observations include spectral line broadening, pronounced frequency shifts, and a spatial gradient of the peak frequency along the chain. The spectral broadening encapsulates effects from both intrinsic dynamical scattering and the complexity of the nonequilibrium environment. To quantify the observed spectral line broadening in the PSD contour plots [Figs. 7(a)–7(d)], the primary PSD peak of each individual lattice site is fitted to a Lorentzian profile, allowing us to extract the local linewidth ${\Gamma}_{i}$:
\begin{equation}
	\begin{aligned}     
		 S_i(\Omega) = \frac{A}{\pi} \frac{\Gamma_i}{(\Omega - \Omega_c)^2 + \Gamma_i^2} \quad.
	\end{aligned}\label{eq17}
\end{equation}
The spatially resolved local linewidths (${\Gamma}_{i}$), obtained after statistical block averaging and independent ensemble averaging, are presented in Figs.~\ref{Fig7}(e)-~\ref{Fig7}(f) with $95\%$ confidence intervals. This quantitative analysis establishes a separation: compared to ${\Gamma}^{\rm Harm}$ and ${\Gamma}^{\rm XY}$, both the translational linewidth (${\Gamma}^{\rm t}$) and rotational linewidth (${\Gamma}^{\rm r}$) in the CXY model exhibit an enhancement.

This separation demonstrates that, for the translational DOF, OPC constitutes an effective intrinsic mechanism that breaks the integrability. For the rotational DOF, it acts as an additional scattering channel that enhances local thermal resistance. These spectral insights are consistent with the spatial temperature gradients shown in Fig.~\ref{Fig3} and the macroscopic heat flux behavior depicted in Fig.~\ref{Fig4}. Furthermore, the linewidths extracted from the CXY model exhibit a negative spatial gradient from the high-temperature (left) to the low-temperature (right) ends. This arises because higher local temperatures excite more intense thermal fluctuations, which, through OPC, generate stronger dynamic self-disorder and consequently lead to broader linewidths.

\begin{figure}[htbp]
	\begin{centering}
		\includegraphics[width=8.5cm]{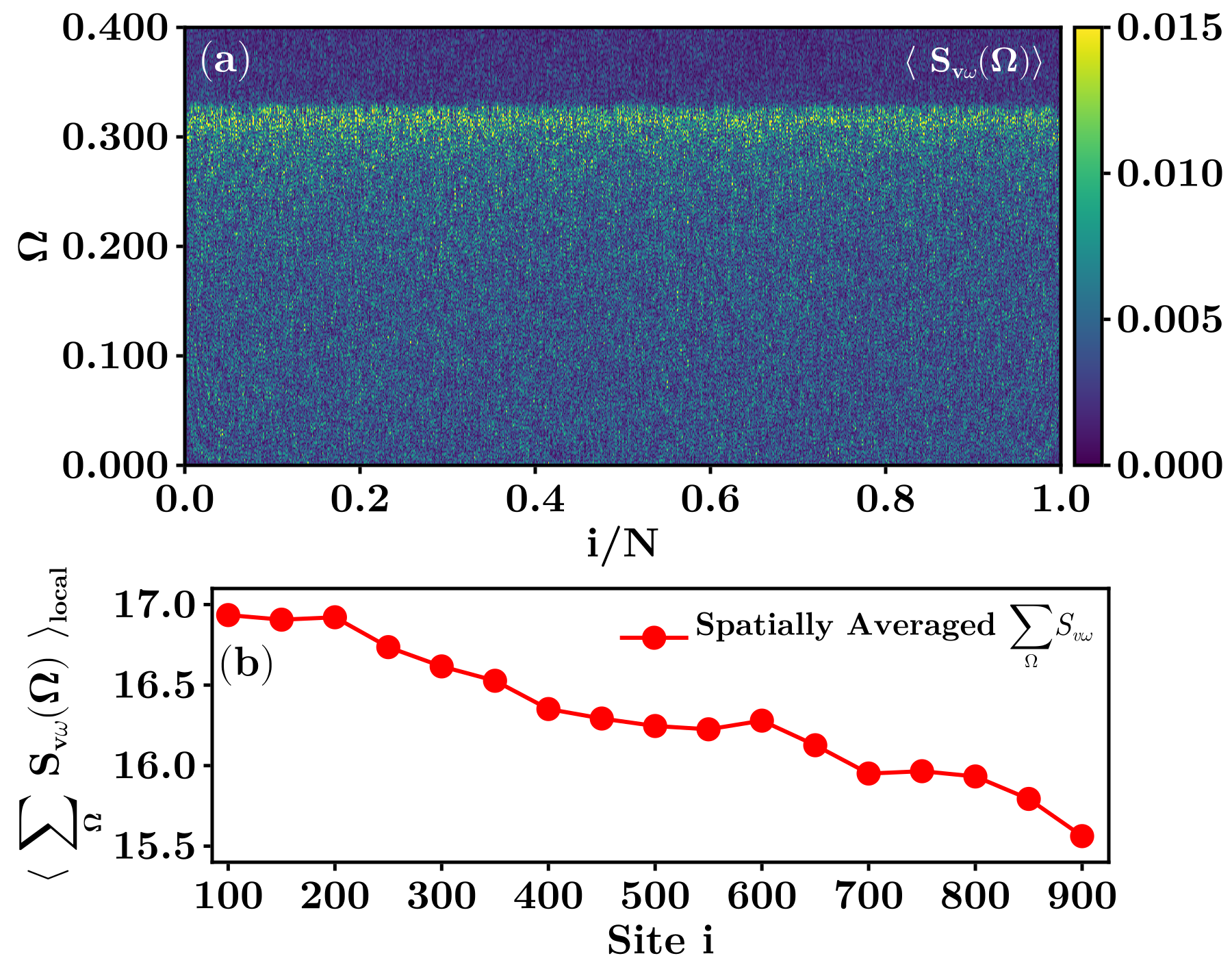}
		\par\end{centering}
	\caption{\label{Fig8} (a) Cross-correlation spectrum between translational and rotational velocities in the CXY model. (b) Spatial distribution of the integrated local cross-correlation spectra in (a). Each data point at site $i$ represents the spatially averaged magnitude over a local segment of 50 consecutive lattice sites (from site $i$ to $i+49$).}
\end{figure}

Beyond spectral broadening, the observed frequency blueshifts and negative spatial frequency gradients reflect a temperature-dependent renormalization of both the effective lattice stiffness and magnetic exchange interactions. At finite temperatures, thermal fluctuations cause the spin correlation function $\langle \cos(\Delta \theta) \rangle$ to depart from its ordered ground-state value of $1.0$, while concurrently generating a nonzero mean square displacement $\langle (\Delta x)^2 \rangle$. These local deviations effectively stiffen the crystal lattice and strengthen the average magnetic coupling between adjacent spins.  Consequently, the enhancements in effective lattice stiffness and magnetic exchange interactions cause the spectrum of the CXY model to blueshift relative to the reference systems. Furthermore, driven by the temperature gradient, distinct local environments emerge along the chain: at the high-temperature end, strong thermal disorder ($\langle \cos(\Delta \theta) \rangle \to 0$) yields a stiffer effective lattice ($k_{\rm eff} \to \beta = 2.0$), pushing vibrational modes to higher frequencies. In contrast, at the low-temperature end, stronger magnetic ordering ($\langle \cos(\Delta \theta) \rangle \to 1$) maintains a softer lattice ($k_{\rm eff} \to \beta - 1.0 = 1.0$), shifting modes to lower frequencies. 

Moreover, in the cross-correlation spectrum $S_{v\omega}(\Omega)$ shown in Fig.~\ref{Fig8}(a), because the captured energy exchange originates primarily from the higher-order coupling term $\frac{1}{4}(\Delta x)^2(\Delta\theta)^2 + \mathcal{O}(\Delta^4)$, the absolute magnitude of the signal is small compared to the dominant lower-order terms. Nevertheless, it remains statistically robust under extensive ensemble averaging. To further quantify the spatial heterogeneity of this inter-subsystem coupling on a macroscopic scale, we sum the cross-correlation spectrum shown in Fig.~\ref{Fig8}(a) along the frequency axis, namely $\sum_{\Omega} S_{v\omega}(\Omega)$, and subsequently perform a spatial block average over local segments, with the results shown in Fig.~\ref{Fig8}(b). The spatially averaged $\langle \sum_{\Omega} S_{v\omega}(\Omega)\rangle_{\rm local}$ exhibits a monotonically decreasing trend from the high-temperature end (left) to the low-temperature end (right) of the chain. This negative spatial gradient is a direct consequence of the imposed temperature bias: higher local temperatures near the left boundary excite larger-amplitude thermal fluctuations in both lattice displacements and spin rotations. These intensified local fluctuations amplify the magnitude of the nonlinear coupling term, thereby driving a stronger local energy transfer between the translational and rotational DOFs. It is this robust, temperature-dependent hybridization mechanism that acts as a microscopic engine, facilitating continuous energy exchange between the subsystems and sustaining the anomalous high-temperature rotational heat flux observed in Fig.~\ref{Fig4}(b).

\begin{figure}[htbp]
	\begin{centering}
		\includegraphics[width=8.5cm]{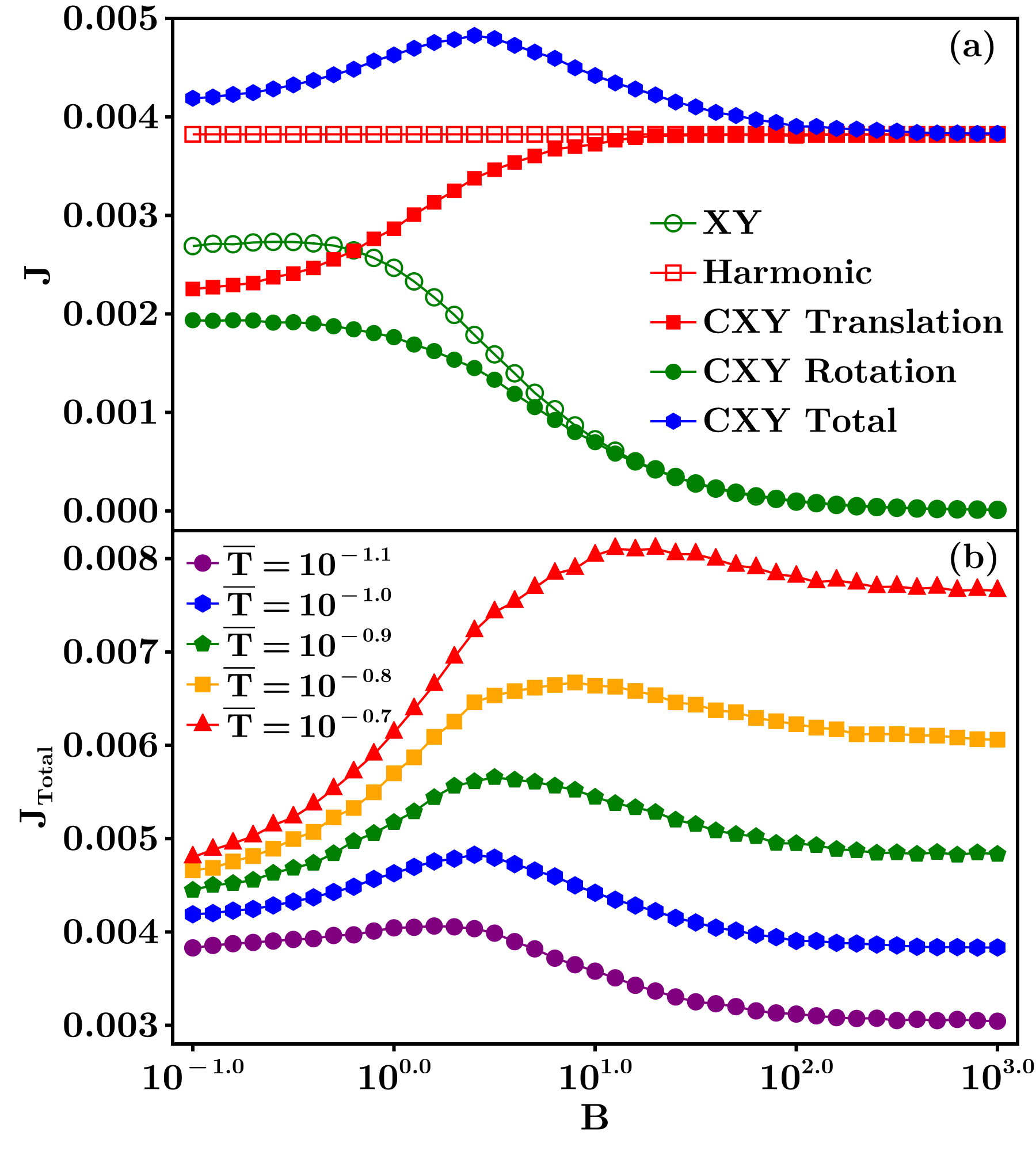}
		\par\end{centering}
	\caption{\label{Fig9} Magnetic-field control of thermal transport. (a) Dependence of the heat flux components on the external magnetic field magnitude $B$ at $\bar{T} = 0.1$. The total heat flux $J_{\rm Total}$ (blue diamonds) exhibits a nonmonotonic peak. Comparisons with the pure harmonic (red squares) and classical XY (green circles) chains are also shown. (b) Total heat flux $J_{\rm Total}$ as a function of average temperature $\bar{T}$ and magnetic field $B$.}
\end{figure}

\subsection{\label{subsec3}Non-Monotonic Magnetic Field Tunability of Heat Flux}

To explore the tunability of thermal transport, we investigated the system's response to an external magnetic field $\textbf{B}$ at $\bar{T}=0.1$. As illustrated in Fig.~\ref{Fig9}(a), the pure harmonic chain is inherently nonmagnetic, leaving its heat flux unaffected by the applied magnetic field. Conversely, the pure XY spin chain exhibits a monotonic decline in heat flux, reflecting the direct suppression of spin fluctuations by the enhanced Zeeman energy. The CXY model, however, displays a hybridized response. As the field magnitude $B$ increases, the translational heat flux component ($J^{\rm t}$) gradually recovers, asymptotically approaching the pure harmonic limit. Simultaneously, the rotational component ($J^{\rm r}$) decays. While this decay mirrors the trend of the pure XY chain, it proceeds at a slower rate due to continuous energy injection from the lattice before eventually coinciding with the pure spin limit.
Notably, the total heat flux $J_{\rm Total}$ in the CXY model exhibits a nonmonotonic dependence on the magnetic field. It initially resides at a low baseline, rises to a maximum near an optimal field strength ($B \approx 10^{0.4}$), and subsequently decays before saturating in the strong-field limit. This maximization behavior is robust across different temperatures, as shown in Fig.~\ref{Fig9}(b), with a distinct heat flux ridge appearing for every $\bar{T}$.

To quantify the effectiveness of this magneto-thermal control, we define a temperature-dependent thermal switching ratio as $R(\bar{T}) = (J_{\rm peak} - J_{\rm sat}) / J_{\rm sat}$, where $J_{\rm peak}$ is the maximum total heat flux at the suitable field and $J_{\rm sat}$ is the saturated heat flux in the strong-field limit. For instance, at $\bar{T}=0.1$ [Fig.~\ref{Fig9}(a)], the system exhibits a substantial switching ratio of approximately $26\%$ ($J_{\rm peak} \approx 0.0048$ vs $J_{\rm sat} \approx 0.0038$). This significant modulation highlights the potential of the CXY framework for operating as a magneto-thermal switch in solid-state caloritronic devices.

\begin{figure}[htbp]
	\begin{centering}
		\includegraphics[width=8.5cm]{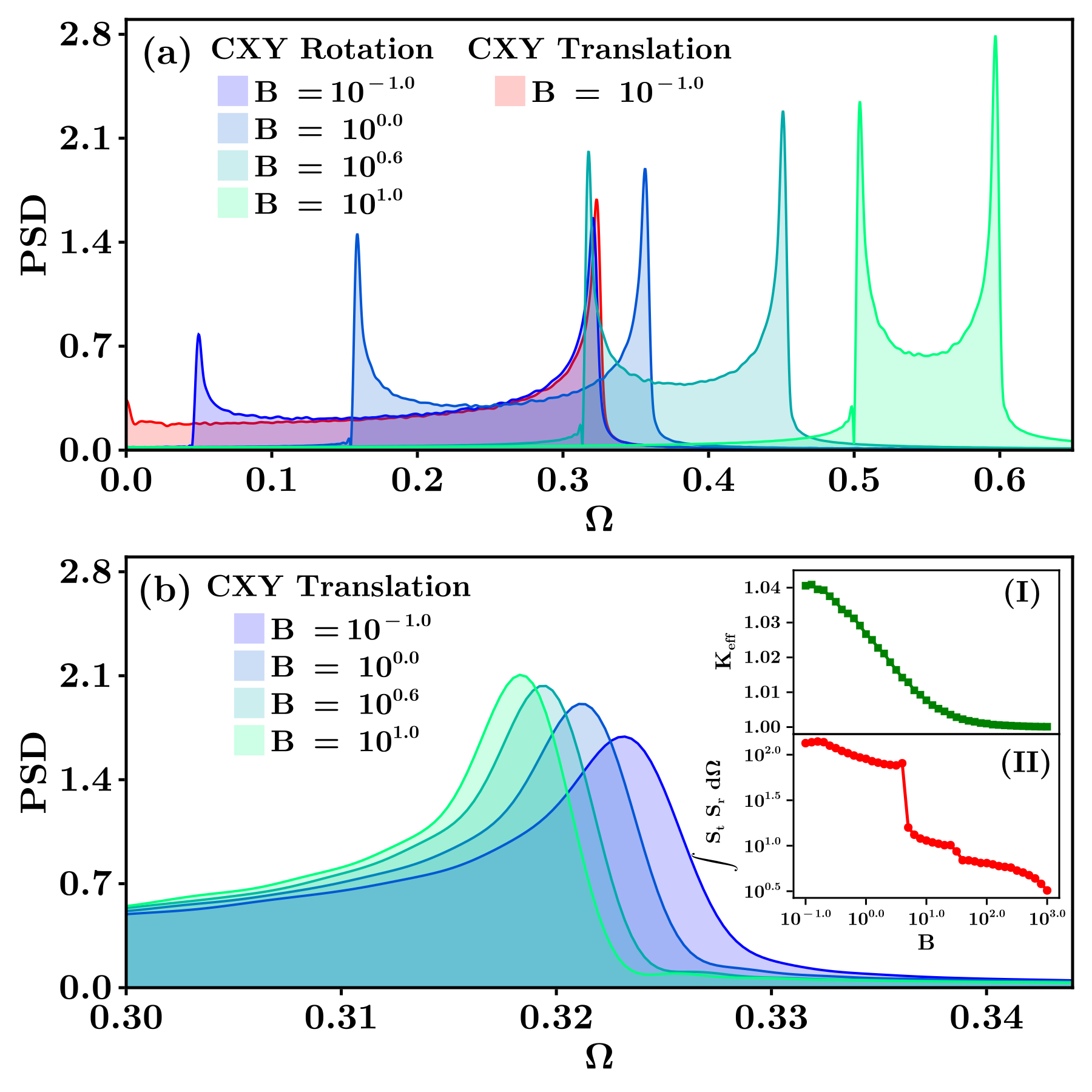}
		\par\end{centering}
	\caption{\label{Fig10} Microscopic dynamical evolution of the CXY model in response to an external magnetic field at an average temperature $\bar{T} = 0.1$. (a) and (b) show the local  PSD for the rotational and translational DOFs, respectively. Insets in (b): (I) The effective lattice stiffness $K_{\rm eff} = \beta - \langle\cos(\Delta\theta)\rangle$ as a function of the magnetic field $B$. (II) The absolute spectral overlap integral $\int S_{\rm t}(\Omega, B) S_{\rm r}(\Omega, B) d\Omega$ versus $B$ on a log-log scale.}
\end{figure}

The microscopic dynamical origin of this macroscopic nonmonotonic heat flux can be elucidated by examining the magnetic-field dependence of the local PSD and the effective lattice stiffness. As illustrated in inset I of Fig.~\ref{Fig10}, as the external magnetic field increases and polarizes the spin configuration ($\langle cos(\Delta\theta)\rangle  \to 1.0$), the lattice softens. This macroscopic thermodynamic softening, governed by OPC, manifests in the microscopic dynamics as a redshift of the translational power spectrum. In contrast to the redshift of the translational spectrum, the spectral lines of the rotational DOF undergo an overall blueshift, driven by the widening of the Zeeman gap [see Fig.~\ref{Fig10}(a)]. 

To quantify the variation in the spectral overlap, we calculate the absolute spectral overlap integral $\int S_{\rm t}(\Omega, B) S_{\rm r}(\Omega, B) d\Omega$ [see inset II in  Fig.~\ref{Fig10}(b)]. On a log-log scale, this overlap integral exhibits a multistage decreasing trend. In the regime $B \leq 10^{0.6}$, the overlap integral decreases slowly, implying a corresponding reduction in the scattering resistance exerted on phonons by spin fluctuations. Macroscopically, this manifests as a gradual increase in the translational heat flux $J^{\rm t}$, whereas the magnon heat flux $J^{\rm r}$ is suppressed by the magnetic field and thereby decreases. The discrepancy between their respective rates of change results in a nonmonotonic peak in the total heat flux $J_{\rm Total}$. As the magnetic field further increases, lower-frequency peak of the spin spectrum intersects with the phonon spectral peak. Although this induces a transient, minor local rebound in the overlap integral, the strong Zeeman energy suppresses the dynamic self-disorder of the system to such a low level that it can no longer decisively impact $J_{\rm t}$ as it approaches the ballistic limit. Ultimately, the two spectral branches separate and the integral undergoes a sharp decline. As the magnetic field increases further, $J^{\rm r}$ gradually approaches $0$ while $J^{\rm t}$ reaches saturation, causing $J_{\rm Total}$ to decrease from its peak value and asymptotically converge to $J^{\rm t}$.

\section{Conclusion and Discussion}

In summary, our numerical investigations of nonequilibrium thermal transport in the 1D CXY model demonstrate that OPC serves as a robust, intrinsic integrability-breaking mechanism. This dynamic coupling alone is sufficient to drive translational heat transport from a ballistic to an anomalous superdiffusive regime. This mechanism offers a alternative to the traditional reliance on structural impurities~\cite{hatano1999heat,fu2019nonintegrability} or strong intrinsic anharmonicity~\cite{zhao2006identifying} to break ballistic transport. Moreover, the OPC-induced phonon-magnon hybridization facilitates continuous energy exchange between the subsystems, sustaining the magnonic heat current at high temperatures. In addition, finite-size scaling analysis reveals a temperature-driven transition in the transport scaling behavior. At low temperatures, the system exhibits an extended preasymptotic finite-size crossover regime due to competition between different system sizes and different wavelength modes. When the spin subsystem transitions into a high-temperature ``molten" phase, the thermal conductivity rapidly enters an apparent scaling regime characterized by an effective exponent $\gamma_{\text{eff}} \approx 1/2$. However, determining whether this effective exponent corresponds to a true asymptotic universality class described by nonlinear fluctuating hydrodynamics remains an open theoretical question that requires a comprehensive hydrodynamic analysis.

Furthermore, the dynamic self-disorder induced by OPC enables a tunable magneto-thermal control mechanism: the interplay between field-induced spin ordering and OPC-driven scattering yields a nonmonotonic dependence of the total heat flux on the external magnetic field. The external magnetic field effectively acts as a tunable scattering filter. As the magnetic field increases, the macroscopic thermodynamic softening of the lattice induces a redshift in the phonon spectrum, whereas the enhanced Zeeman gap causes a blueshift in the spin spectrum. These opposing spectral shifts reduce the spectral overlap between the two subsystems, thereby suppressing intersubsystem scattering and maximizing the overall thermal transport at an optimal magnetic field. Conversely, a strong saturation field heavily suppresses the spin dynamics, restricting thermal transport to lattice vibrations. These findings not only deepen the theoretical understanding of integrability breaking and finite-size effects in low-dimensional systems, but also highlight the potential of exploiting internal scattering channels, phonon-magnon hybridization, and external fields for the design of tunable solid-state caloritronic devices~\cite{wang2008phononics}.

\begin{acknowledgments}
	
  This work was funded by the National Natural Science Foundation
of China (Grants No.~12565006, No. 12265017 and No. 12247205),
Yunnan Province Ten Thousand Talents Plan Young and Elite Talents
Project and Yunnan Province Computational Physics and Applied Science
and Technology Innovation Team.

\end{acknowledgments}

\bibliographystyle{apsrev4-1}
\bibliography{reference.bib}

\end{document}